\documentclass[aps,prc,reprint,amsmath,amssymb,
superscriptaddress,nofootinbib,floatfix,longbibliography]{revtex4-2}
\ifdefined\pdfminorversion\pdfminorversion=7\fi

\usepackage[utf8]{inputenc}
\usepackage{graphicx}
\usepackage{placeins}
\usepackage{bm}
\usepackage{url}
\usepackage[bookmarksnumbered,bookmarksopen,colorlinks,
citecolor=blue,linkcolor=blue,urlcolor=blue]{hyperref}

\newcommand{\sNN}{\sqrt{s_{\rm NN}}}

\begin{document}
\flushbottom
\title{Probing nuclear structure with directed flow in $^{20}$Ne+$^{20}$Ne collisions at $\sqrt{s_{\rm NN}}=3$ GeV}

\author{Jing Gu}
\author{Jinhui Chen}
\author{Jie Zhao}
	\address{Key Laboratory of Nuclear Physics and Ion-beam Application (MOE), Institute of Modern Physics, Fudan University, Shanghai 200433, China}
	\address{Shanghai Research Center for Theoretical Nuclear Physics, NSFC and Fudan University, Shanghai 200438, China}

\begin{abstract}
\begin{description}

\item[Background]
Elliptic and higher-order flow in high-energy light-ion collisions probe the initial nuclear geometry.
At collision energies of a few GeV, baryon stopping and the longer
spectator passage time may make directed flow ($v_1$) sensitive to the spatial distribution of nucleons.

\item[Purpose]
We investigate the sensitivity of directed flow to the nuclear structure of $^{20}$Ne and its dependence on collision energy.

\item[Methods]
We use the ultrarelativistic quantum molecular dynamics (UrQMD) model to calculate charged-particle $v_1$ as a function of pseudorapidity and transverse momentum in $^{20}$Ne+$^{20}$Ne collisions at $\sqrt{s_{\rm NN}}=3$ and 200 GeV.
A spherical Woods-Saxon density serves as the reference for comparison with a deformed Woods-Saxon density and a five-$\alpha$ clustered configuration.
Supplementary calculations are performed at 3 GeV using JAM with a momentum-dependent mean field.

\item[Results]
At 3~GeV, both the deformed and clustered configurations yield smaller $v_1$ at low transverse momentum and a smaller magnitude of $v_1$ at intermediate pseudorapidity than the spherical reference.
The JAM calculations reproduce this qualitative trend. In UrQMD, the directed flow signal at low transverse momentum is of order $10^{-2}$ at 3~GeV and $10^{-4}$-$10^{-3}$ at 200~GeV.
With the available statistics, the differences among the three configurations are more clearly resolved at 3 GeV.

\item[Conclusions]
The larger directed flow signal at low energies facilitates the experimental resolution of comparable relative changes in $v_1$ due to nuclear structure.
Our results suggest that low-energy directed flow can provide a complementary probe of light-nuclear structure alongside measurements of elliptic and higher-order flow at high energies.

\end{description}
\end{abstract}
\maketitle

\section{Introduction}
\label{sec:introduction}

In light nuclei, cluster correlations coexist with single-particle motion and collective deformation~\cite{Freer2007,VonOertzen2006}.
A prominent example is $^{20}\mathrm{Ne}$, which exhibits strong quadrupole deformation and produced $\alpha$-cluster correlations, as evidenced by its low-lying rotational spectrum, large electric quadrupole transition strength, and $^{16}\mathrm{O}+\alpha$ resonant elastic scattering data~\cite{Pritychenko2016,Nauruzbayev2017}.
Recent microscopic calculations within nuclear lattice effective field theory (NLEFT) and the projected generator coordinate method (PDCM) support a strongly prolate, refection-asymmetric intrinsic structure of $^{20}\mathrm{Ne}$, characterized by a distinctive bowling-pin-like geometry~\cite{Giacalone2025}.

The collision of two such nuclei samples a different overlap geometry for each orientation and each realization of their nucleon positions. 
In high-energy nuclear collisions, the initial collision geometry depends on both the intrinsic nuclear density and nucleon
correlations. Smooth deformed and clustered configurations can produce distinct overlap geometries even when they have similar
rms radii and leading multipole moments. 
For $^{20}$Ne, both five-$\alpha$ and $^{16}$O+$\alpha$ cluster arrangements have been considered in nuclear-structure studies~\cite{Li2025,Yamaguchi2023}.

Collective flow maps the initial collision geometry onto the final-state momentum distribution~\cite{Broniowski2014,Alver2010,JiaShape2022}.
At high collision energies, elliptic flow and mean transverse momentum are used to constrain quadrupole
deformation~\cite{STAR:2024wgy,Giacalone2020,GiacaloneConstraint2020,GiacaloneJia2021,JiaHuangZhang2022}.
Triangular flow is sensitive to octupole deformation and cluster arrangements~\cite{ZhangJia2022,Broniowski2014,Zhang:2025zrm}, 
while flow cumulants and correlations offer additional constraints on nuclear shape, including triaxiality~\cite{JiaGiacaloneReview2024,JiaTriaxial2022,Wang:2024mce}.
In light nuclei, localized nuclear clusters can induce deviations from the deformation-flow relations derived for systems with smooth density distributions~\cite{Wang2024Deformation}.
The comparison of smooth and clustered configurations of the same isotope thus provides a means to probe the sensitivity of collective flow observables to intrinsic nuclear structure~\cite{JiaGiacaloneReview2024,Wang2024Deformation,Li2025,STAR:2025ivi}.

For $^{20}\mathrm{Ne}$, calculations with microscopic densities predict changes in elliptic flow~\cite{Giacalone2025}.
Flow correlations and spectator observables offer additional sensitivity to the arrangement of $\alpha$ clusters~\cite{Liu2025,Li2025,Liu2024}.
Recent studies of $^{16}\mathrm{O}+{}^{16}\mathrm{O}$ collisions at RHIC and LHC energies have examined flow fluctuations and candidate
cluster geometries~\cite{PrasadO16FlowFluct2025,Zhang:2024vkh,ZhaoO16RHIC2026,STAR:2025ivi,Chen:2026gka}.
Additional investigations have explored collective effects in $^{16}\mathrm{O}+^{16}\mathrm{O}$ and $^{20}\mathrm{Ne}+^{20}\mathrm{Ne}$ collisions,
compared symmetric and asymmetric collision systems, and studied symmetry-plane correlations~\cite{ConstantinLightIons2026,HuangJiaSmallSystems2025,PrasadSahooSPC2026}.

At RHIC, STAR has compared anisotropic flow in d+$^{197}$Au and $^{16}$O+$^{16}$O collisions at matched multiplicity~\cite{STAR:2025ivi}. 
At the LHC, ALICE and CMS have reported elliptic and triangular flow in $^{16}$O+$^{16}$O and $^{20}$Ne+$^{20}$Ne collisions at $\sNN=5.36$~TeV. 
Comparisons with hydrodynamic models incorporating nuclear structure support the sensitivity of these observables to the initial geometry~\cite{ALICEOONe2026,CMSOONe2026}.
ATLAS has measured $v_2$-$v_4$ in the same systems and observed enhanced $v_2$ in central $^{20}$Ne+$^{20}$Ne collisions relative to $^{16}$O+$^{16}$O,
consistent with expectations for a prolate neon nucleus~\cite{ATLASOONe2026}.

At Fermi energies, extended quantum molecular dynamics (EQMD) calculations have demonstrated the sensitivity of proton directed flow to $\alpha$-cluster
configurations in $^{16}$O+$^{16}$O and $^{16}$O+$^{197}$Au collisions~\cite{GuoO16Flow2017,GuoO16Au2019}.
Direct-photon flow has also been proposed as a probe of nuclear clustering in this energy regime~\cite{ShiMaPhotonFlow2021}.

At collision energies of a few GeV, stronger baryon stopping and longer spectator passage times affect sideward deflection 
and modify elliptic flow through spectator shadowing~\cite{Danielewicz2002,Nara2020,Nara2022,Du2023,LiuShi2024}.
Measurements in $^{197}$Au+$^{197}$Au collisions at $\sNN=3$~GeV show sizable baryon directed flow and negative midrapidity $v_2$, with
the latter indicating preferential out-of-plane emission~\cite{STAR3GeVFlow,STAR3GeVLightNuclei}.
The initial nuclear density distribution may influence both baryon stopping and sideward momentum transfer during the collision~\cite{Du2023,LiuShi2024,Reichert2025}.
These considerations motivate the investigation of directed flow as a nuclear-structure probe in the few-GeV regime.
However, the extent to which directed flow can distinguish different intrinsic configurations of light nuclei in this energy regime remains to be explored.
If structure-induced differences survive the transport evolution, the larger magnitude of directed flow at low collision energies may facilitate their experimental resolution.

In this work, we study reaction-plane directed flow in $^{20}$Ne+$^{20}$Ne collisions at $\sNN=3$ and 200~GeV using
spherical Woods-Saxon (WS), deformed Woods-Saxon (DWS), and five-$\alpha$ clustered initializations.
The DWS ensemble serves as a smooth deformed reference with an rms radius close to that of the clustered ensemble.
We calculate $v_1(\eta)$ and $v_1(p_{\rm T})$ for each configuration and evaluate their ratios to the WS baseline to quantify the relative structure dependence.
We compare the sensitivity of directed flow to nuclear structure at the two collision energies.
Additional JAM calculations incorporating mean-field interactions are performed at 3~GeV to examine whether the observed structure dependence persists within a different transport framework.

\section{Model and analysis}
\label{sec:model}

\subsection{Nuclear initialization}
\label{subsec:structure}

Each of the WS, DWS, and five-$\alpha$ initializations contains 10 protons and 10 neutrons.
The deformed and clustered densities are defined in the intrinsic frame.
A minimum separation of $d_{\min}=0.8$~fm between nucleon centroids is imposed in all three initializations.
All configurations are recentered, and independent uniform spatial rotations are applied to the projectile and target to represent unpolarized beams.

\paragraph{Spherical Woods-Saxon.}

Nucleon centroids are sampled from
\begin{equation}
 \rho_{\rm WS}(r)=
 \frac{\rho_0}{1+\exp[(r-R_{\rm WS})/a]},
 \label{eq:sphericalWS}
\end{equation}
with $a=0.545$~fm and the UrQMD radius $R_{\rm WS}=1.128A^{1/3}-0.89A^{-1/3}$~fm.
The normalization satisfies $\int d^3r\,\rho_{\rm WS}=A$.
Sequential acceptance enforces the minimum separation without imposing $\alpha$ substructure.

\paragraph{Deformed Woods-Saxon.}

The axially deformed Woods-Saxon density is~\cite{JiaShape2022,Wang2024Deformation}
\begin{align}
 \rho_{\rm DWS}(r,\theta)&=
 \frac{\rho_0}{1+\exp\{[r-R(\theta)]/a\}},
 \nonumber\\
 R(\theta)&=R_0c_V[1+\beta_2Y_{20}(\theta)],
 \label{eq:deformedWS}
\end{align}
with $\beta_2=0.46$, $a=0.545$~fm, and $R_0=1.09R_{\rm WS}$. The volume-conservation factor for the deformed surface is
\begin{equation}
 c_V=\left[
 1+\frac{3\beta_2^2}{4\pi}
 +\frac{16\beta_2^3}{35}
 \left(\frac{5}{16\pi}\right)^{3/2}
 \right]^{-1/3}.
\end{equation}
The value $\beta_2=0.46$ is adopted from the deformation used in $^{20}$Ne coupled-channels studies~\cite{Piasecki2009}.
We retain only the quadrupole term and choose the radius factor 1.09 to bring the sampled rms radius close to that of the cluster ensemble.

\paragraph{Five-$\alpha$ configuration.}

We adopt a five-$\alpha$ geometry for $^{20}$Ne~\cite{Wang2024Deformation,Li2025,Brink1966}.
Four centers form a regular tetrahedron. 
The fifth lies on the axis through one vertex and the center of the opposite face. With the origin at the tetrahedron center, their positions are
\begin{align}
 \bm R_1 &= (0,0,D_1), \nonumber\\
 \bm R_2 &=
 \left(\frac{2\sqrt{2}}{3}D_1,0,-\frac{D_1}{3}\right),
 \nonumber\\
 \bm R_{3,4} &=
 \left(-\frac{\sqrt{2}}{3}D_1,
 \pm\sqrt{\frac{2}{3}}D_1,-\frac{D_1}{3}\right),
 \nonumber\\
 \bm R_5 &= (0,0,-D_2),
 \label{eq:fivealpha-centers}
\end{align}
where $D_1$ is the tetrahedron circumradius and $D_2$ is the distance of the fifth center from the tetrahedron center.
For the parameters in Table~\ref{tab:clusterparameters}, $k=D_2/D_1=1.402$, giving a reflection-asymmetric triangular bipyramidal configuration.

Each centroid carries two protons and two neutrons. The reference one-body density before imposing the sampling constraints is a sum of five Gaussians,
\begin{equation}
 \rho_{5\alpha}(\bm r)=
 \frac{4}{\pi^{3/2}b_\alpha^3}
 \sum_{a=1}^{5}
 \exp\!\left[
 -\frac{|\bm r-\bm R_a|^2}{b_\alpha^2}
 \right],
 \label{eq:fivealpha-density}
\end{equation}
where $b_\alpha$ is the single-nucleon Gaussian width and $\int d^3r\,\rho_{5\alpha}=20$.
We take $b_\alpha=1.46$~fm from the Bloch-Brink calculation~\cite{Wang2024Deformation}.
The distances used here are $D_1=2.425$~fm and $D_2=3.400$~fm.
The four nucleons of each $\alpha$ cluster have their center of mass fixed at the prescribed centroid.
Configurations with any pair separation below $d_{\min}$ are rejected, and the nucleus is recentered.
This Brink-inspired coordinate sampler retains localized spatial correlations without implementing microscopic
antisymmetrization~\cite{Brink1966,Wang2024Deformation,Li2025}.

\begin{figure*}[tbp]
 \centering
 \includegraphics[width=0.9\textwidth]
 {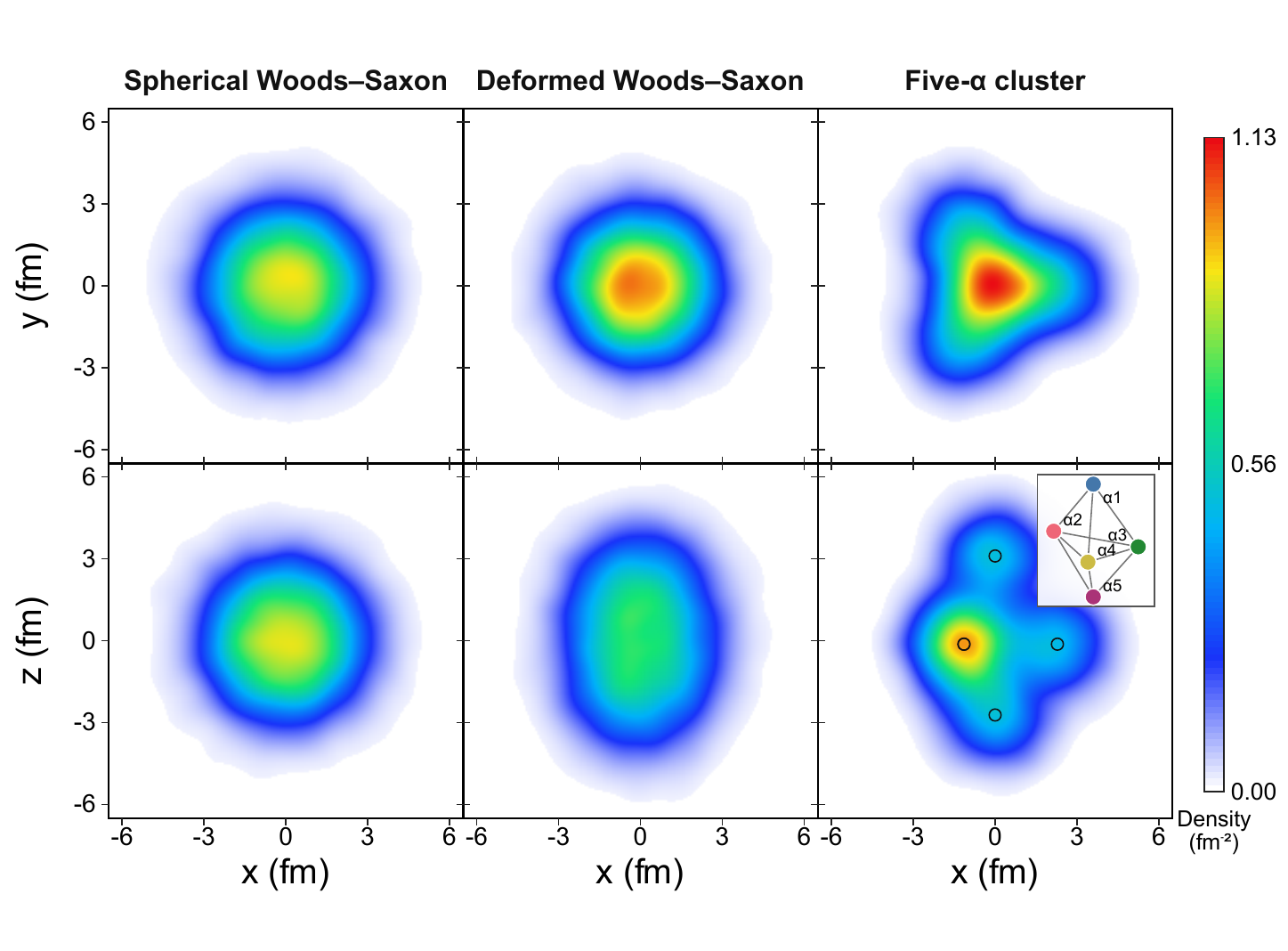}
\caption{Intrinsic nucleon-centroid densities of
$^{20}$Ne for WS, DWS, and cluster, projected onto
the $x$-$y$ (top) and $x$-$z$ (bottom) planes.
The projected densities are normalized to $A=20$
and smoothed with a common Gaussian width of
$\sigma=0.42$~fm for visualization.
Open circles mark the recentered $\alpha$ centroids,
and the inset illustrates the five-$\alpha$ geometry
specified in Eq.~\eqref{eq:fivealpha-centers}.}
 \label{fig:ne20density}
\end{figure*}

Figure~\ref{fig:ne20density} shows the intrinsic densities of the accepted configurations before random orientation.
The WS density is spherical on average, the DWS density is elongated, and the clustered density exhibits a five-center pattern.

Table~\ref{tab:sampledproperties} lists the rms radii and intrinsic density-moment deformations of the
accepted configurations, using the conventions of Refs.~\cite{Wang2024Deformation,Li2025}. These quantities are calculated as
\begin{equation}
\begin{aligned}
 R_{\rm rms} &= \sqrt{\langle r^2\rangle},\\
 \beta_\ell^* &=
 \frac{4\pi}{3R_{\rm rms}^{\ell}}
 \left\langle r^\ell Y_{\ell0}(\theta)\right\rangle,
 \quad \ell=2,3.
\end{aligned}
\label{eq:nuclear-moments}
\end{equation}
Here, $r$ and $\theta$ denote the radial coordinate and polar angle of a nucleon relative to the nuclear center of mass and intrinsic $z$ axis, respectively.

\begin{table}[tbp]
\begin{minipage}[t]{0.48\textwidth}
\caption{Parameters adopted for the five-$\alpha$ sampler.
The geometry follows Ref.~\cite{Li2025}, and the
Gaussian width follows Ref.~\cite{Wang2024Deformation};
$d_{\min}$ is common to all three initializations.}
\label{tab:clusterparameters}
\begin{ruledtabular}
\begin{tabular}{lcc}
Parameter & Meaning & Value (fm) \\
\hline
$D_1$ & tetrahedron circumradius & 2.425 \\
$D_2$ & fifth-center distance & 3.400 \\
$b_\alpha$ & Gaussian spatial width & 1.460 \\
$d_{\min}$ & minimum pair distance & 0.800 \\
\end{tabular}
\end{ruledtabular}
\end{minipage}\hfill
\begin{minipage}[t]{0.48\textwidth}
\caption{Intrinsic rms radii and density-moment
deformations of the three $^{20}$Ne initializations.}
\label{tab:sampledproperties}
\begin{ruledtabular}
\begin{tabular}{lrrr}
Ensemble & $R_{\rm rms}$ (fm) & $\beta_2^*$ & $\beta_3^*$ \\
\hline
WS      & 2.910 & $-0.020$ & $-0.013$ \\
DWS     & 3.091 & 0.602    & $-0.020$ \\
Cluster & 3.140 & 0.491    & 0.252 \\
\end{tabular}
\end{ruledtabular}
\end{minipage}
\end{table}

The rms radius of the clustered structure is about 8\% larger than that of WS (Table~\ref{tab:sampledproperties}).
The rms radii of DWS and cluster differ by approximately 1.6\%, but their quadrupole and octupole moments are different.

For each configuration, UrQMD samples nucleon momenta using its standard local Fermi-gas prescription~\cite{Bass1998,Bleicher1999}.

\begin{figure*}[tbp]
  \centering
  \includegraphics[width=0.47\textwidth]{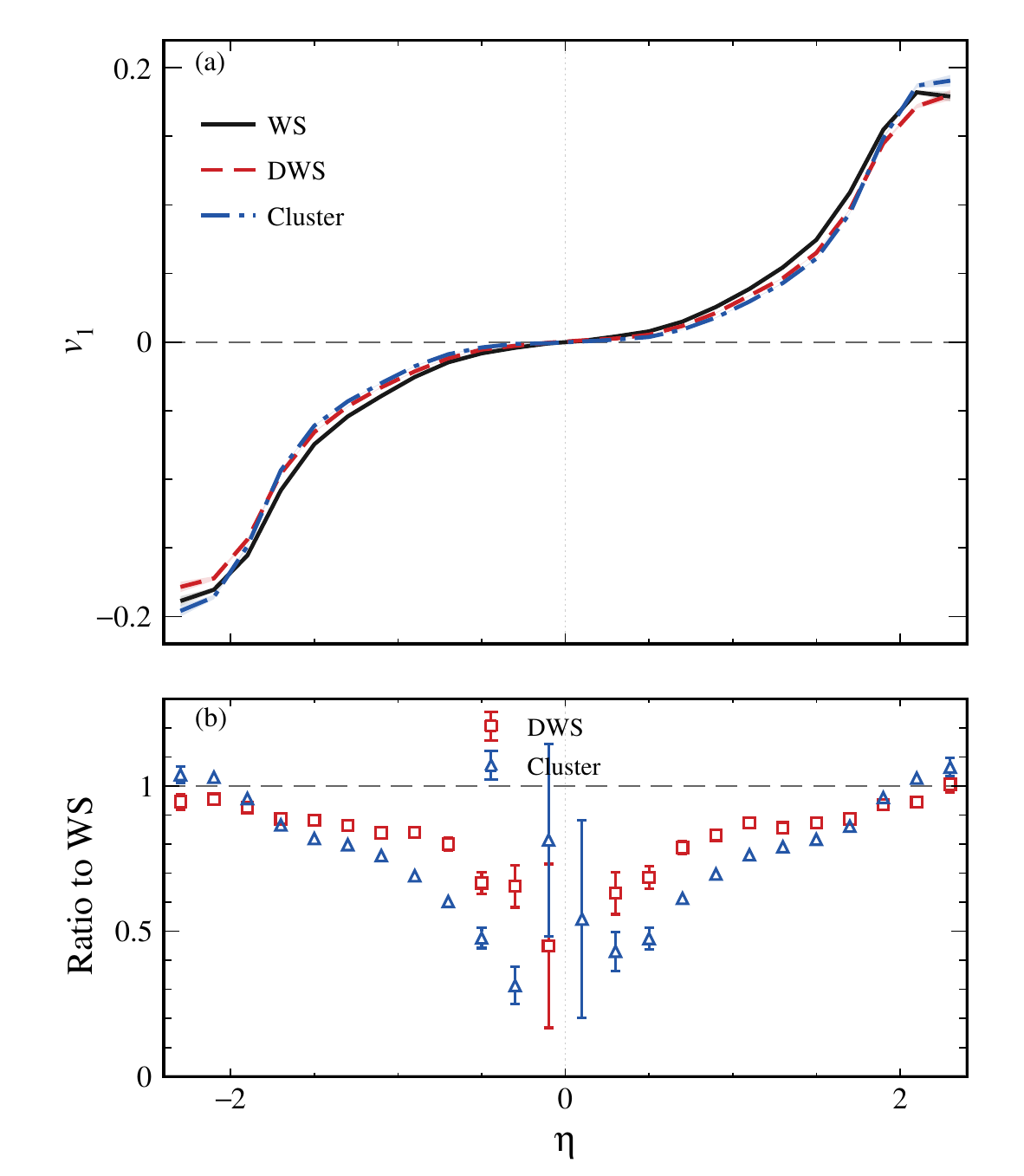}\hfill
  \includegraphics[width=0.47\textwidth]{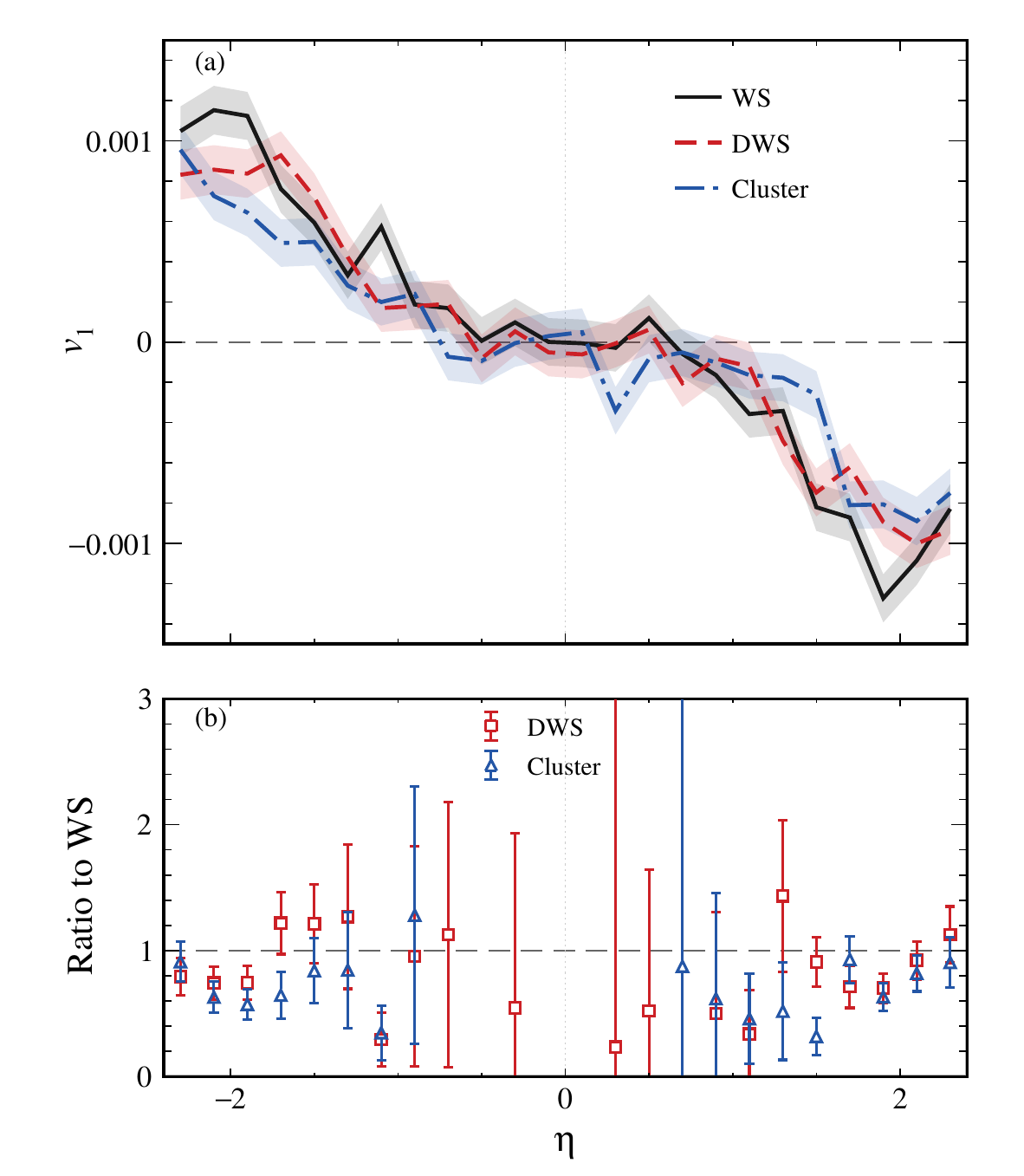}
  \caption{Directed flow versus pseudorapidity (top)
  and ratios to WS (bottom) at $\sNN=3$~GeV (left)
  and 200~GeV (right), for charged particles including
  $\pi^\pm$, $K^\pm$, and protons with
  $0.4\leq p_{\rm T}\leq5$~GeV/$c$ and
  $0\leq b\leq4$~fm.
  Black, red, and blue curves denote WS, DWS, and
  cluster, respectively.
  The shaded bands in the upper panels represent
  statistical uncertainties on $v_1$, while the error
  bars in the lower panels represent the propagated
  statistical uncertainties on the ratios, evaluated as described
  in Sec.~\ref{subsec:flow}.}
  \label{fig:v1-eta}
\end{figure*}

\subsection{Transport model calculations}
\label{subsec:transport}

We use UrQMD (version 4.0), which includes hadronic scattering, resonance decays, and string
dynamics~\cite{Bass1998,Bleicher1999}. We modify only the nuclear initialization and run UrQMD in cascade mode without mean fields or a hydrodynamic stage. We sample the impact parameter $b$ with probability density proportional to $b$ over $0\leq b\leq4$~fm and evolve each event to 100 fm/$c$. At each energy, all three configurations use the same transport settings. The UrQMD samples contain $1.6\times10^7$ events per initialization at 3~GeV and $1.2\times10^7$ events per initialization at 200~GeV.

At 3~GeV, we also use the JAM hadronic transport model~\cite{Nara2000,Nara2019JAM}
with hadronic collisions and a momentum-dependent mean field~\cite{Nara2022}.
We use the MH2 parameter set, which gives a hard nuclear equation of state with incompressibility $K=380$~MeV~\cite{Nara2022}.
The Skyrme-type interaction is implemented as a Lorentz vector, with Gaussian overlap-width parameter $L=2.0$~fm$^2$~\cite{Nara2022}.
The JAM calculations use the spatial sampling prescriptions and parameters of Sec.~\ref{subsec:structure}. JAM retains its own local-density and Fermi-momentum prescriptions.
The sample contains $4.0\times10^6$ events per initialization, with the same impact-parameter sampling as in the UrQMD calculations.
JAM events are evolved to 100~fm/$c$ with a time step of 0.2~fm/$c$, without a hydrodynamic stage or final-state nuclear coalescence.

\subsection{Directed flow analysis}
\label{subsec:flow}
We apply the same particle selection in both models.
The charged particles include $\pi^\pm$, $K^\pm$, and protons, with $0.4\leq p_{\rm T}\leq5$~GeV/$c$ and $|\eta|\leq5$
in the nucleon-nucleon center-of-mass frame. For each pseudorapidity bin, we calculate the particle-weighted average
\begin{equation}
 v_1=\left\langle
 \cos(\phi-\Psi_{\rm RP})
 \right\rangle,
 \label{eq:directed-flow}
\end{equation}
where $\phi$ is the particle azimuth and the reaction plane angle $\Psi_{\rm RP}=0$ is known in the simulations~\cite{PoskanzerVoloshin1998}.
For the transverse-momentum dependence, we reverse the sign of the backward-hemisphere contribution before averaging over $0<|\eta|<2$.

The differences between initializations are expressed by the ratios $R_1^X=v_1^X/v_1^{\rm WS}$, with $X=\mathrm{DWS},\mathrm{cluster}$.
Ratios are interpreted away from unity of the WS reference.
Statistical uncertainties are evaluated separately for each nuclear initialization using independently generated event samples and propagated to the ratios.

\begin{figure*}[tbp]
  \centering
  \includegraphics[width=0.47\textwidth]{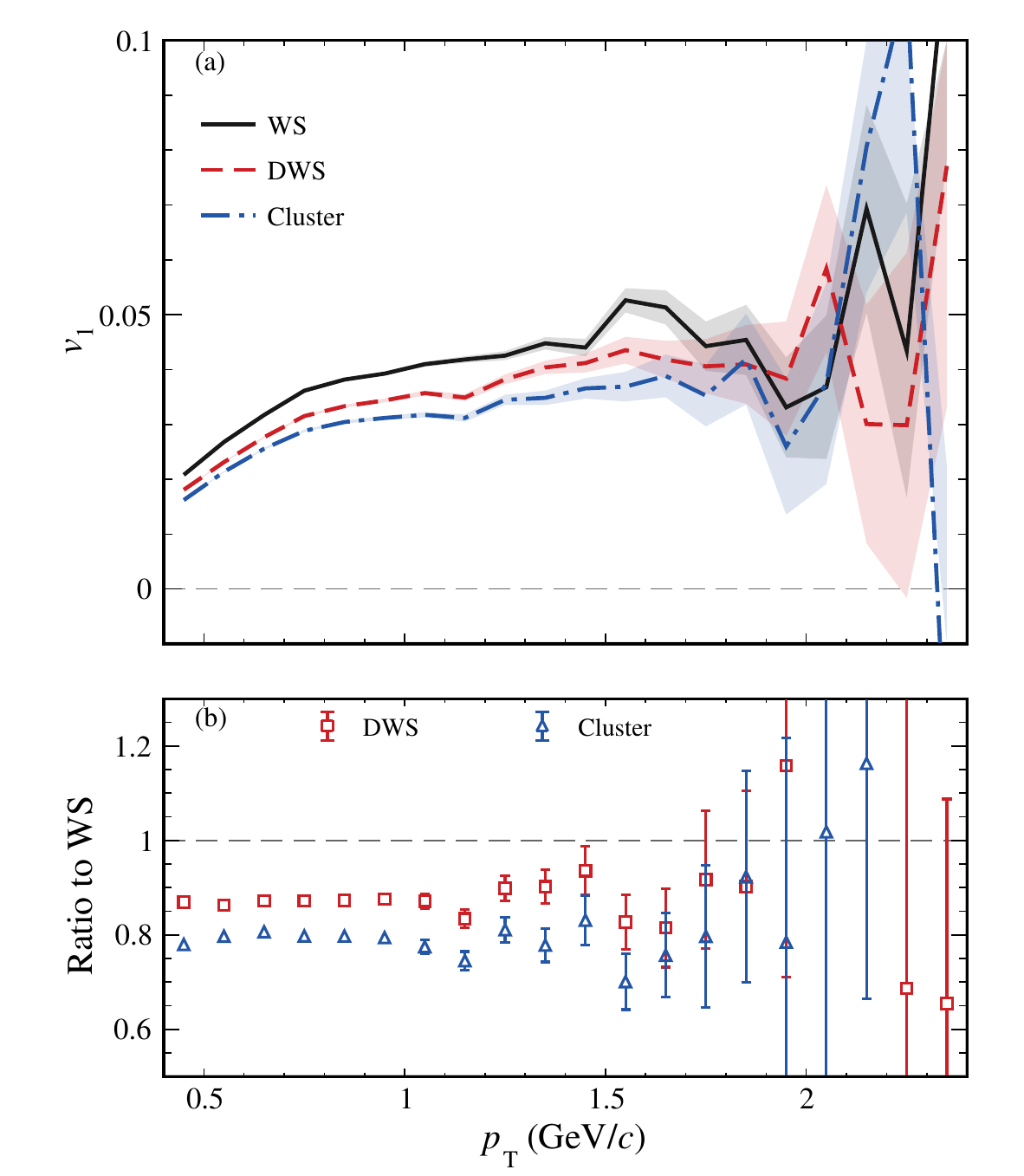}\hfill
  \includegraphics[width=0.47\textwidth]{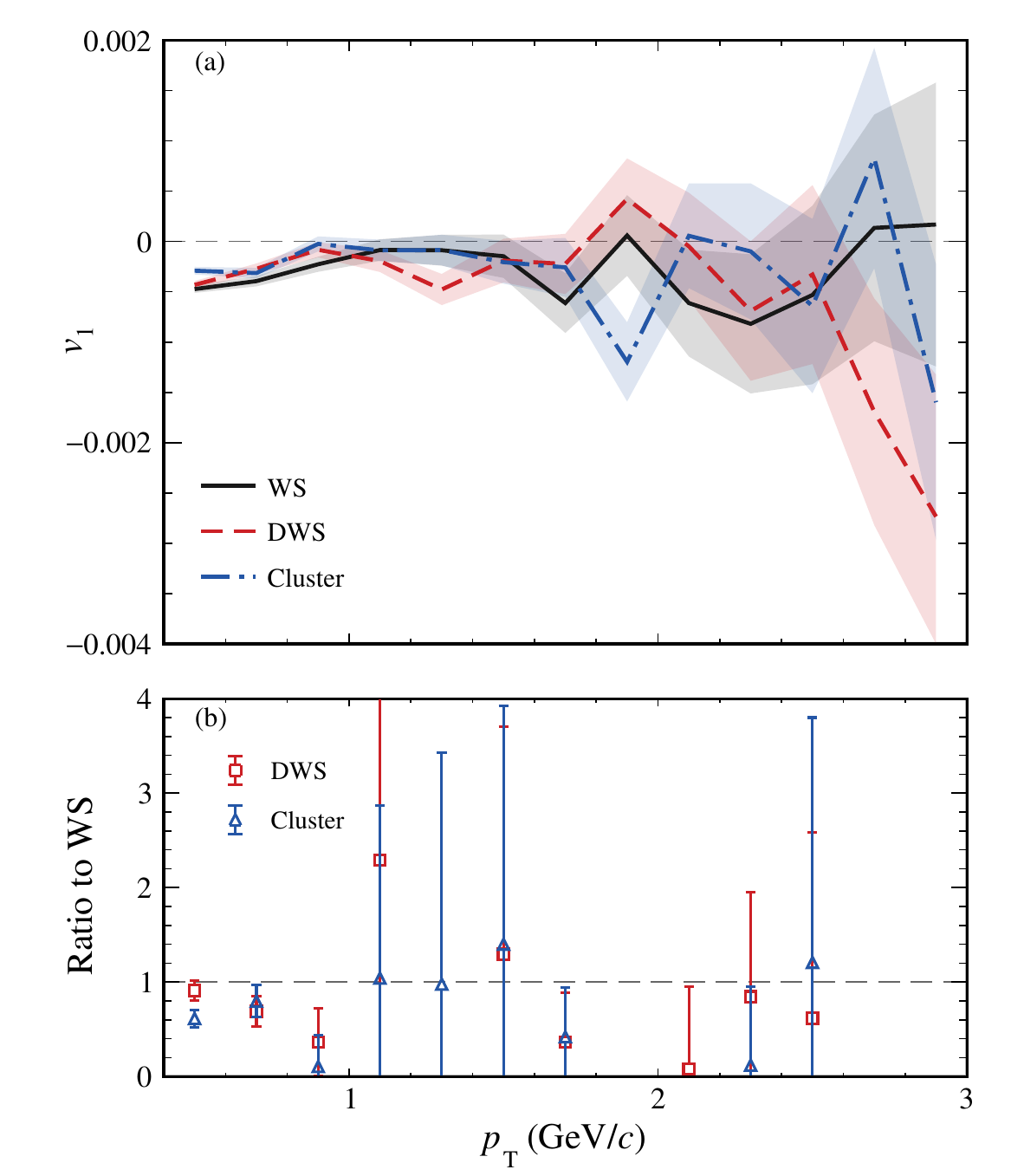}
  \caption{Directed flow versus transverse momentum
  (top) and ratios to WS (bottom) at $\sNN=3$~GeV
  (left) and 200~GeV (right), with the
  backward-hemisphere sign reversed for $0<|\eta|<2$.
  Particle selections, impact-parameter range,
  colors, and error-bar conventions are as in
  Fig.~\ref{fig:v1-eta}.}
  \label{fig:v1-pt}
\end{figure*}

\section{Results and discussion}
\label{sec:results}

\subsection{Pseudorapidity dependence}
Figure~\ref{fig:v1-eta} compares the directed flow $v_1(\eta)$ for the three nuclear initializations at $\sNN=3$ and 200~GeV.
At 3~GeV, $v_1(\eta)$ is approximately antisymmetric about midrapidity and increases with $\eta$.
For approximately $0.5\lesssim|\eta|\lesssim1.7$, WS generally gives the largest $|v_1|$, cluster the smallest, and DWS lies between them.
This ordering is observed on both sides of the midrapidity, indicating a dependence of the directed flow on the initial nuclear configuration.

The separation depends on pseudorapidity. The cluster/WS ratio is approximately $0.6$-$0.9$ over $0.6\lesssim|\eta|\lesssim1.8$.
The ratios approach unity near $|\eta|\simeq2$, where the separation between the three initializations becomes smaller, and cluster/WS exceeds unity in the outermost bins.
The pseudorapidity dependence of the ratios indicates that changing the nuclear configuration does not simply rescale $v_1$.
Near midrapidity, where the WS result approaches zero, the large uncertainties of the ratios prevent a reliable assessment of the relative structure dependence.

At 200~GeV, $v_1$ is of order $10^{-3}$ at intermediate pseudorapidity and is negative on the positive-$\eta$ side.
At larger pseudorapidities, the clustered central values generally lie closer to zero than WS, while the DWS results show a less systematic deviation from WS.
However, the relative structure dependence is less precisely determined than at 3~GeV, particularly where the WS reference is small.
The separation between different nuclear configurations is better resolved at 3~GeV within the simulated statistics.

\subsection{Transverse-momentum dependence}

Figure~\ref{fig:v1-pt} shows the transverse-momentum dependence of directed flow for the three nuclear initializations.
At 3~GeV, $v_1(p_{\rm T})$ is of order $10^{-2}$ at low transverse momentum.
For $0.4<p_{\rm T}<1.3$~GeV/$c$, WS generally gives the largest $v_1$, cluster the smallest, and DWS lies between them, consistent with the ordering
observed at intermediate pseudorapidity.

The DWS/WS ratio is typically $0.83$-$0.90$, while the cluster/WS ratio is approximately $0.75$-$0.81$, corresponding to reductions of 10\%-17\% and 19\%-25\%, respectively, relative to WS.
Both ratios vary relatively little with $p_{\rm T}$ in this range.
The reduction from WS to DWS shows a dependence on smooth changes in the nuclear density; the further reduction for cluster separates the five-$\alpha$ configuration from the deformed reference.
At higher $p_{\rm T}$, the available statistics do not establish a consistent ordering of the three initializations.

At 200~GeV, low-$p_{\rm T}$ directed flow is of order $10^{-4}$-$10^{-3}$.
Below about 1~GeV/$c$, cluster gives smaller central values of $|v_1|$ than WS, while DWS/WS is consistent with unity within statistical uncertainties.
The large uncertainties on the ratios preclude a firm conclusion about the $p_{\rm T}$ dependence of the structure effect.
Small WS values and sign changes further limit the ratio comparison at higher $p_{\rm T}$.

The differences between the three nuclear configurations are better resolved at 3~GeV than at 200~GeV within the available statistics.
For comparable particle statistics and azimuthal variances, the larger $|v_1|$ at 3~GeV leads to smaller relative statistical uncertainties.
Although the present uncertainties limit a quantitative comparison of the relative structure response between the two energies, the larger directed-flow signal
at low collision energies may facilitate experimental studies of nuclear structure.

\subsection{Comparison with JAM}
\label{subsec:jam}

To examine whether the nuclear-structure dependence observed in UrQMD persists within a different transport framework, we perform JAM calculations incorporating mean-field interactions at
$\sNN=3$~GeV.

\begin{figure}[tbp]
  \centering
  \includegraphics[width=\columnwidth]{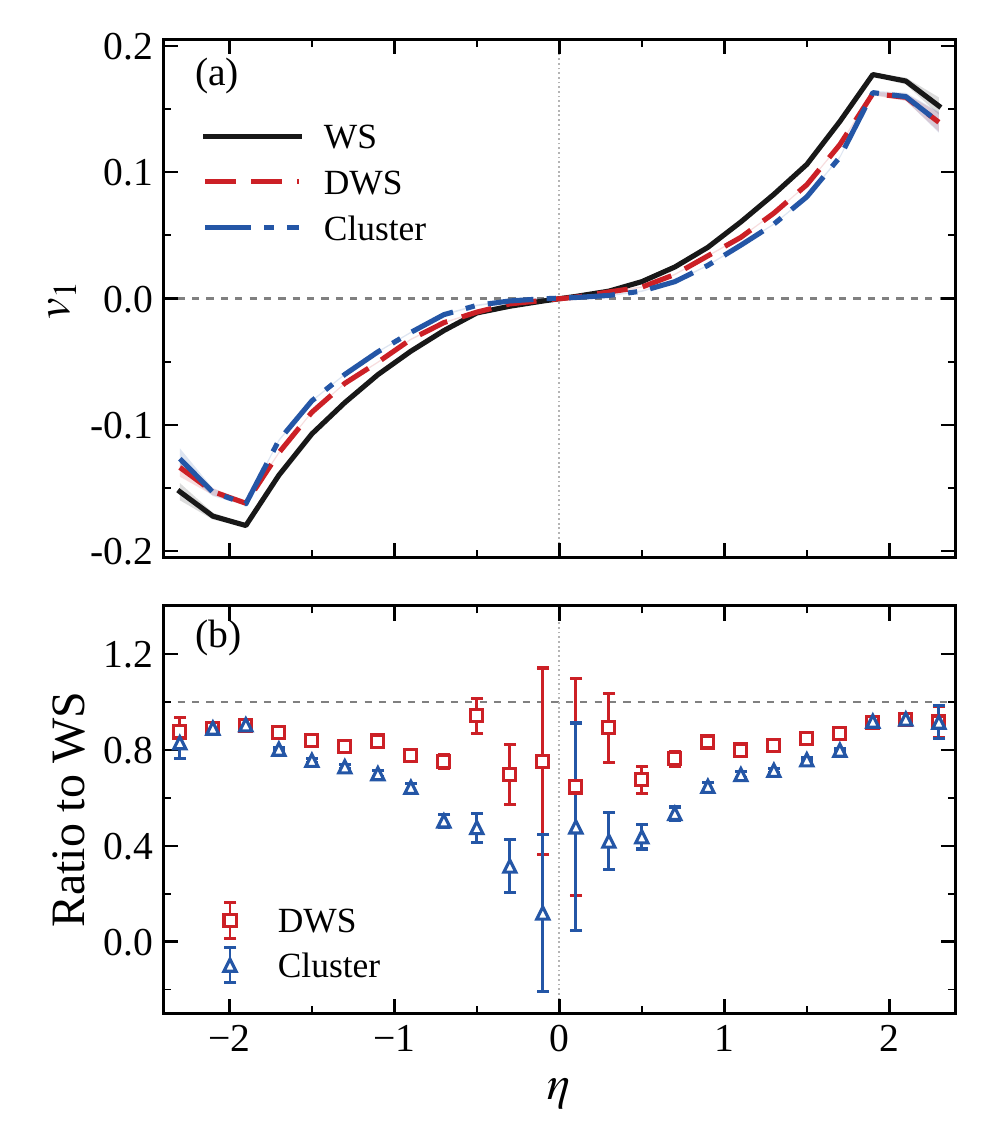}
  \caption{Charged-particle directed flow versus
  pseudorapidity (top) and ratios to WS (bottom)
  in $^{20}$Ne+$^{20}$Ne collisions at
  $\sNN=3$~GeV, calculated using JAM with
  mean-field interactions.
  Particle selections, colors, and statistical
  uncertainty conventions are as in
  Fig.~\ref{fig:v1-eta}.}
  \label{fig:jam-eta}
\end{figure}

Figure~\ref{fig:jam-eta} shows the pseudorapidity dependence of directed flow for the three nuclear initializations.
Over approximately $1.0\lesssim|\eta|\lesssim1.8$, WS generally gives the largest $|v_1|$, cluster the smallest, and DWS lies between them, 
consistent with the qualitative ordering observed in UrQMD.

\begin{figure}[tbp]
  \centering
  \includegraphics[width=\columnwidth]{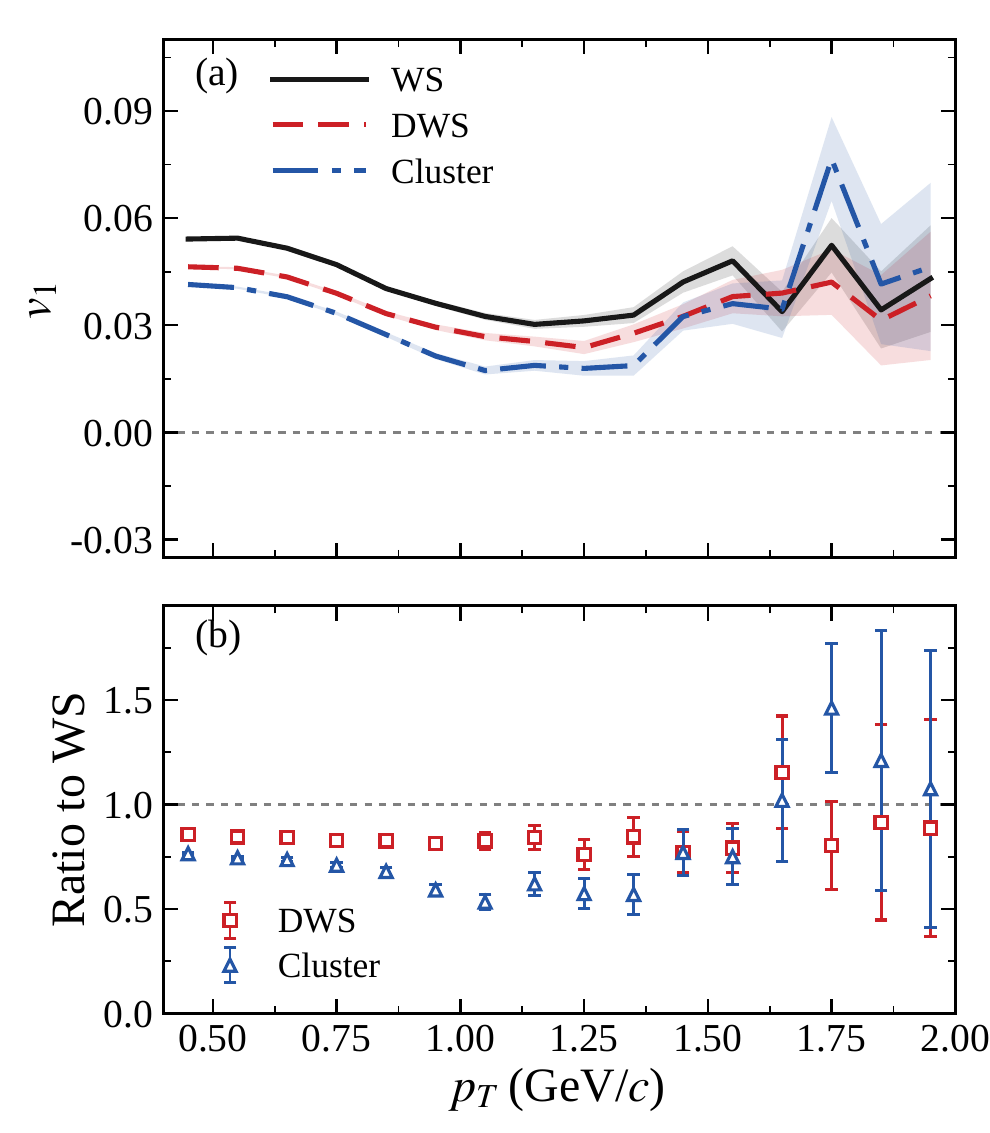}
  \caption{Charged-particle directed flow versus
  transverse momentum (top) and ratios to WS
  (bottom) in $^{20}$Ne+$^{20}$Ne collisions at
  $\sNN=3$~GeV, calculated using JAM with
  mean-field interactions.
  The backward-hemisphere sign is reversed for
  $0<|\eta|<2$, as in Fig.~\ref{fig:v1-pt}.
  Other selections and plotting conventions
  are as in Fig.~\ref{fig:jam-eta}.}
  \label{fig:jam-pt}
\end{figure}

A similar structure dependence is observed in $v_1(p_{\rm T})$, as shown in Fig.~\ref{fig:jam-pt}.
At low transverse momentum, WS generally gives the largest $v_1$, cluster the smallest, and DWS lies between them.
For $0.4<p_{\rm T}<0.8$~GeV/$c$, the DWS/WS ratio remains near 0.85, while the cluster/WS ratio ranges from approximately 0.71 to 0.76.

Although the magnitude of $v_1$ and the $p_{\rm T}$ dependence of the ratios differ between
UrQMD and JAM, the qualitative ordering of the three nuclear initializations persists at low transverse momentum.
The JAM calculations incorporating mean-field interactions thus provide further support for the nuclear-structure dependence observed in the UrQMD cascade calculations.

\subsection{Physical implications}
\label{sec:discussion}

The comparison between DWS and cluster is particularly relevant to nuclear structure studies.
Despite an rms-radius difference of approximately 1.6\%, the two configurations produce different directed-flow responses.
DWS has a larger $\beta_2^*$, whereas cluster has a sizable $\beta_3^*$ and localized nucleon correlations (Table~\ref{tab:sampledproperties}).
These results suggest that directed flow is sensitive to nuclear structure beyond the overall nuclear size.
Since the multipole moments, spatial correlations, and associated Fermi-momentum distributions all differ, this comparison does not determine their individual
contributions~\cite{JiaGiacaloneReview2024,Wang2024Deformation,Liu2025,Li2025}.

For a characteristic radius $R=3$~fm, the spectator passage time $t_{\rm pass}\simeq2R/(\gamma_{\rm cm}v_{\rm cm})$ is about 4.8~fm/$c$ at 3~GeV and 0.056~fm/$c$ at 200~GeV.
The longer passage time at 3~GeV allows spectator matter to interact with the collision system for a longer period during its early evolution.
Together with baryon stopping, this may account for part of the low-energy response to the initial nuclear density~\cite{Du2023,LiuShi2024,Reichert2025}.
The present calculations do not separate the contributions from baryon stopping and spectator interactions.

Elliptic and higher-order anisotropic flows in high-energy collisions provide important constraints on intrinsic nuclear structure.
The observed structure dependence in both UrQMD and JAM, together with the larger directed-flow signal at low collision energies, 
suggests that directed flow at collision energies of a few GeV can serve as a complementary probe of nuclear structure in light-ion collisions.

\section{Conclusions}
\label{sec:conclusions}

We have investigated the sensitivity of directed flow to the initial nuclear structure in $^{20}$Ne+$^{20}$Ne collisions at $\sNN=3$ and 200~GeV using the UrQMD transport model with spherical
Woods-Saxon, deformed Woods-Saxon, and Brink-inspired five-$\alpha$ initializations.
At 3~GeV, WS generally gives the largest directed flow, cluster the smallest, and DWS lies between them at low transverse momentum.
For $0.4<p_{\rm T}<1.3$~GeV/$c$, the DWS/WS ratio is typically $0.83$-$0.90$, while the cluster/WS ratio is approximately $0.75$-$0.81$.
A similar ordering is observed in $v_1(\eta)$ at intermediate pseudorapidity.

Despite their similar rms radii, the DWS and clustered configurations produce different directed flow responses, 
suggesting that directed flow maybe sensitive to nuclear structure beyond the overall nuclear size.
JAM calculations with mean-field interactions at 3~GeV reproduce the qualitative ordering observed in UrQMD at low transverse momentum,
providing further support for the nuclear-structure dependence of directed flow.

At $\sNN=200$~GeV, the magnitude of directed flow is much smaller, and the available statistics limit the quantitative determination of its relative structure dependence.
Under comparable measurement conditions, the larger directed flow signal at low collision energies may facilitate the experimental resolution of structure-induced differences.
Our results suggest that directed flow at collision energies of a few GeV can serve as a complementary probe of nuclear structure in light-ion collisions,
alongside elliptic and higher-order anisotropic flows at high collision energies.

Possible settings for future tests include CBM at FAIR, MPD at NICA, HIAF, NA61/SHINE at the CERN SPS, and the proposed J-PARC-HI program~\cite{CBM2017,MPD2022,HIAF2024,Bai:2026syt,NA612014,NA61LightIon2023,TanakaJPARCHI2025,JPARCHIWebsite}.
Future light-ion directed flow measurements at these facilities could test the predicted nuclear structure dependence across different collision energies and nuclear species.

\FloatBarrier
\begin{acknowledgments}
This work is supported in part by the National Key Research and Development Program of China under Contract No. 2022YFA1604900, by the National Natural Science Foundation of China under Contract No. 12275053, No. 12625501, No. 12690095 and No. 12547102. 
\end{acknowledgments}

\bibliography{ref}

\end{document}